\documentclass[10pt,amsmath,amssymb,aps,nofootinbib,notitlepage,prl,superscriptaddress,twocolumn]{revtex4-1}

\usepackage{xcolor}
\definecolor{linkcolor}{RGB}{150,50,60}
\usepackage[colorlinks=true,allcolors=linkcolor]{hyperref}

\let\originalleft\left
\let\originalright\right
\renewcommand{\left}{\mathopen{}\mathclose\bgroup\originalleft}
\renewcommand{\right}{\aftergroup\egroup\originalright}

\newcommand{\br}[1]{\left[#1\right]}
\newcommand{\pa}[1]{\left(#1\right)}
\newcommand{\ed}{\mathop{}\!\mathrm{d}}
\newcommand{\pd}{\mathop{}\!\partial}

\newcommand{\ma}{\mathfrak{a}}
\newcommand{\mb}{\mathfrak{b}}

\begin{document}

\title{\Large{Nonlinear Love symmetry of the Kerr black hole}}

\author{Jibril Ben Achour}
\affiliation{Universit\'e de Lyon, ENS de Lyon, Laboratoire de Physique, France}
\affiliation{Institut de Math\'ematiques de Bourgogne, Universit\'e Bourgogne Europe, France}
\author{Alexandru Lupsasca}
\affiliation{Vanderbilt University, USA}

\begin{abstract}
To linear order, the tidal Love numbers of a Kerr black hole vanish for stationary, axisymmetric tides.
Beyond this sector, where tides can vary in time or azimuth, the Kerr black hole generically exhibits a nonzero tidal response.
We provide a unified explanation of these tidal properties by identifying an exact, infinite-dimensional symmetry of stationary, axisymmetric \mbox{spin-$s$} perturbations of Kerr.
Remarkably, this Love symmetry acts before separation of variables and distinguishes applied tides from induced responses by their opposite dilatation weights.
We further show how time or azimuthal dependence breaks the full conformal symmetry.
Crucially, the scalar Love symmetry admits a nonlinear realization in a subsector of twisting Weyl-Papapetrou solutions of general relativity.
At finite amplitude, the resulting solution-generating map dresses Kerr with stationary, axisymmetric tides without inducing a decaying multipole of the distortion potential.
This explains the vanishing of nonlinear Kerr tidal Love numbers in this sector.
\end{abstract}

\maketitle

The black hole uniqueness theorem states that every asymptotically flat, stationary vacuum black hole in four-dimensional general relativity belongs to the Kerr family, characterized by its mass $M$ and angular momentum $J$~\cite{Carter1971}.
The Kerr geometry possesses a rich set of hidden symmetries.
In particular, these symmetries underlie the separability of the geodesic and wave equations, facilitating the calculation of observable signatures.

In the presence of an external tidal field, distorted black hole geometries are no longer asymptotically flat and thus evade the no-hair theorem.
What, then, remains of black hole uniqueness in a tidal environment?
In particular, does the black hole acquire independent multipole moments in response to the applied field?
This response is encoded in the tidal Love numbers (TLNs).
For Schwarzschild, it has been demonstrated that no static gravitational tide induces a linear tidal response, irrespective of its multipolar structure: both electric and magnetic TLNs vanish~\cite{Binnington2009,Damour2009,Kol2012,Landry2015,Pani2015,Hui2021}.
Remarkably, this rigidity extends beyond linear order~\cite{Riva2024}, and persists to all orders in the static, axisymmetric Weyl sector~\cite{Gurlebeck2015,Combaluzier2025}.
Beyond this sector, nonzero cubic TLNs have also recently been reported~\cite{Bucciotti2026}.
For Kerr, the situation is more subtle.
At linear order, the Kerr TLNs likewise vanish for stationary, axisymmetric tides~\cite{LeTiec2021,LeTiecCasals2021,Chia2021,Charalambous2021a}.
For the full tidal response, this property breaks down when the tidal source depends on time or azimuth~\cite{LeTiecCasals2021,LeTiec2021}.
Moreover, stationary fermionic tides, which are necessarily nonaxisymmetric, generically exhibit nonzero TLNs, as shown recently in Ref.~\cite{Chakraborty2026}.
In turn, the nonlinear response of the Kerr black hole has been less explored thus far, but preliminary results suggest that the cancellation of linear Kerr TLNs persists in the fully nonlinear regime for tides that are both stationary and axisymmetric~\cite{Gounis2025}.

The exceptional rigidity of Schwarzschild and Kerr black holes has prompted the search for hidden symmetries governing black hole tidal response.
Such a Love symmetry would act as a solution-generating map, taking Schwarzschild or Kerr out of the asymptotically flat sector and dressing the hole with an external tide without introducing independent response multipoles.
Several complementary symmetries have been identified.
After separation of variables, static scalar perturbations of Schwarzschild exhibit horizontal symmetries acting at fixed multipole $\ell$ and vertical ladder symmetries relating different multipoles~\cite{Hui2022,BenAchour2022}.
These symmetries were later extended to electromagnetic and gravitational perturbations~\cite{BerensEtAl2025}.
For Kerr, several conformal symmetries have been identified in the near-zone approximation~\cite{Charalambous2022,Hui2022NZ}.

In this Letter, we identify an exact Noether symmetry of the reduced Teukolsky action and derive its finite transformations.
Crucially, this two-dimensional conformal symmetry acts before separation of the radial and polar variables.
Translations by solutions of the reduced field equation enlarge it to an infinite-dimensional Love symmetry, extending the Schwarzschild construction of Ref.~\cite{BenAchour2022} to Kerr.
Remarkably, the infinitesimal conformal generators reproduce the $\mathfrak{sl}(2,\mathbb{R})$ algebra identified in Ref.~\cite{Lupsasca2025}.
The conformal symmetry breaks for nonzero frequency or azimuthal number, thereby delineating the regime in which symmetry enforces the vanishing of the linear Kerr TLNs, in agreement with Refs.~\cite{LeTiecCasals2021,LeTiec2021}.

Finally, we show that the scalar Love symmetry admits a nonlinear realization in an integrable subsector of the Weyl-Papapetrou solution space.
Concretely, we show that a harmonic translation of the distortion potential generates a finite tidal deformation of Kerr without exciting an independent decaying branch.
This construction extends the nonlinear Love symmetry of the static Weyl sector of Ref.~\cite{Combaluzier2025} to twisting solutions, providing a symmetry-based derivation of the vanishing of nonlinear Kerr TLNs in the stationary, axisymmetric sector studied in Ref.~\cite{Gounis2025}.
As an explicit example, we construct an exact solution describing a Kerr black hole immersed in a stationary, axisymmetric quadrupolar tidal field.
Crucially, all TLNs vanish exactly.

\par\smallskip\noindent\textbf{Linear Kerr tidal response.}---\ignorespaces
Consider a subextremal Kerr black hole with specific angular momentum $a=J/M$.
In Boyer-Lindquist coordinates $(t,r,x,\phi)$, let
\begin{align}
    x=\cos\theta,\quad y=r-M,\quad \kappa=\sqrt{M^2-a^2},\nonumber\\
    \Delta=r^2-2Mr+a^2=y^2-\kappa^2,\quad D=y^2-\kappa^2x^2.
\end{align}
We denote the Teukolsky operator for a mode $e^{-i\Omega t+im\phi}$ of spin weight $s$ by $\mathcal{T}_{\Omega,m}^{(s)}$, with the overall sign chosen as in Eq.~(5) of Ref.~\cite{Lupsasca2025}.
For stationary, axisymmetric perturbations $\Psi^{(s)}$, the Teukolsky master equation~\cite{Teukolsky1973} reduces to
\begin{align}
    \label{ex:Teukolsky}
    0=\mathcal{T}_{0,0}^{(s)}\Psi^{(s)}
    =\Bigg[&\Delta^{-s}\pd_r\pa{\Delta^{s+1}\pd_r}
    +\pd_x\br{\pa{1-x^2}\pd_x}\nonumber\\
    &-\frac{s^2x^2}{1-x^2}+s\Bigg]\Psi^{(s)}.
\end{align}
The restriction to $m=0$ already excludes fermions.
Indeed, for half-integer spin, regular spin-weighted harmonics have $m\in\mathbb{Z}+\tfrac12$.

To identify the two radial branches, we introduce the dimensionless radius $u=y/\kappa$, in terms of which the outer horizon lies at $u=1$.
Up to normalization, the usual separable solutions are~\cite{Lupsasca2025}
\begin{align}
    \label{ex:Separation}
    \Psi^{(s)}&=\sum_{\ell\geq |s|}R_\ell^{(s)}(r)\,{}_sY_{\ell 0}(\theta),\\
    \label{ex:Legendre}
    R_\ell^{(s)}&=\Delta^{-s/2}
    \br{a_\ell^{(s)}P_\ell^{|s|}(u)+b_\ell^{(s)}Q_\ell^{|s|}(u)}.
\end{align}
Here, $P_\ell^{|s|}$ and $Q_\ell^{|s|}$ are associated Legendre functions of the first and second kinds.
In the overlap region $M\ll r\ll\mathcal R_{\rm ext}$, where $\mathcal R_{\rm ext}$ is the scale of the external field, the two branches have leading behavior $R_\ell^{(s)}\sim A_{\ell s}r^{\ell-s}+B_{\ell s}r^{-\ell-s-1}$.
The first describes the applied tide and the second its induced response.
The Love number $k_{\ell s}\propto B_{\ell s}/A_{\ell s}$ is proportional to $b_\ell^{(s)}/a_\ell^{(s)}$ up to a convention-dependent normalization.

For $s=0$, the $Q$ branch diverges logarithmically at $u=1$, while for nonzero integer $s$, a logarithmic term persists even in a horizon-regular tetrad.
Hence, smoothness at the future horizon selects the $P$ branch.
Thus $b_\ell^{(s)}=0$ and the Love number vanishes for every regular mode.
We now ask how the symmetry of the \emph{unseparated} equation distinguishes these two branches.

\par\smallskip\noindent\textbf{Love symmetry of Kerr perturbations.}---\ignorespaces
To exhibit the symmetry of the reduced action, we work in Weyl coordinates~\cite{Lupsasca2025},
\begin{align}
    \label{ex:Weyl}
    \rho=\sqrt{\Delta\pa{1-x^2}},\qquad z=yx.
\end{align}
Rescaling the field to $\chi_s=\Delta^{s/2}\Psi^{(s)}$ gives
\begin{align}
    \label{ex:Reduction}
    \Delta^{s/2}\mathcal{T}_{0,0}^{(s)}\Psi^{(s)}&=\frac{D}{\rho}\mathcal{D}_s\chi_s,
\end{align}
where $\mathcal{D}_s=\pd_\rho\pa{\rho\pd_\rho}+\pd_z\pa{\rho\pd_z}- s^2 / \rho$.
For $s=0$, this is just the axisymmetric Laplace equation in flat three-dimensional space.
For any $s$, a second rescaling $\phi_s=\sqrt{\rho}\,\chi_s$ gives the reduced Teukolsky action
\begin{align}
    \label{ex:Action}
    S_s[\phi_s]=\frac12\int\ed\rho\,\ed z\,
    \br{(\pd\phi_s)^2+\frac{s^2-1/4}{\rho^2}\phi_s^2},
\end{align}
where $(\pd\phi_s)^2=(\pd_\rho\phi_s)^2+(\pd_z\phi_s)^2$.
For a complex field one can treat the two real components separately.

Remarkably, Equation~\eqref{ex:Action} is the action of a scalar of mass squared $s^2-1/4$ on the hyperbolic plane.
Indeed, in the complex coordinate $W=z+i\rho$, the associated metric
\begin{align}
    \label{ex:Hyperbolic}
    \ed s_H^2=\frac{\ed W\,\ed\bar W}{(\operatorname{Im} W)^2}
\end{align}
has Gaussian curvature $-1$.
Its conformal factor drops out of the kinetic term in two dimensions and supplies precisely the factor $\rho^{-2}$ in the mass term.

Following Ref.~\cite{BenAchour2022}, consider a locally invertible holomorphic map between domains in the upper half-plane given by
\begin{subequations}
\begin{align}
    \label{ex:Map}
    \widetilde W&=F(W),\\
    \label{ex:Pullback}
    \widetilde\phi_s(W,\bar W)&=\phi_s\pa{F(W),\overline{F(W)}}.
\end{align}
\end{subequations}
For a domain $\mathcal U$ on which $F$ is one-to-one, consider the finite variation of the reduced action
\begin{align}
    \Delta_F S_s=S_s[\phi_s;F(\mathcal U)]-S_s[\widetilde\phi_s;\mathcal U].
\end{align}
A change of variables gives, with $\ed^2W=\ed z\,\ed\rho$,
\begin{align}
    \Delta_F S_s&=-2\pa{s^2-\tfrac14}\int_{\mathcal U}\ed^2W\,
    \mathcal A_F\widetilde\phi_s^2,\\
    \mathcal A_F&=\frac{|F'(W)|^2}{\br{F(W)-\overline{F(W)}}^2}
    -\frac{1}{(W-\bar W)^2}.
\end{align}
The kernel $\mathcal A_F$ encodes the conformal anomaly of the two-dimensional field theory.
It also appears in two-dimensional conformal field theory, where it measures the change of a two-point function of conformal weight one~\cite{MaldacenaStanfordYang2016,MertensTuriaciVerlinde2017}.
If $F$ extends analytically across a real interval with real values and $F^\prime\ne0$ there, the boundary limit of $\mathcal A_F$ is one sixth of the Schwarzian derivative $F'''/F'-\tfrac32(F''/F')^2$, in agreement with Ref.~\cite{BenAchour2022}.

For integer $s$, the action is invariant for arbitrary fields precisely when $\mathcal A_F=0$, i.e., when $F$ preserves the metric \eqref{ex:Hyperbolic}.
The orientation-preserving isometries form the group $\mathsf{PSL}(2,\mathbb{R})$ of real M\"obius transformations
\begin{align}
    \label{ex:Mobius}
    F(W)=\frac{\mathsf a W+\mathsf b}{\mathsf c W+\mathsf d},\qquad \mathsf a\mathsf d-\mathsf b\mathsf c=1.
\end{align}
Matrices differing by an overall sign give the same map.
Since $\operatorname{Im} F(W)=|F'(W)|\rho$, undoing the two field redefinitions yields the finite transformation of the physical Teukolsky field
\begin{align}
    \label{ex:Finite}
    \widetilde\Psi^{(s)}
    =|F'|^{1/2}\pa{\frac{\Delta\circ F}{\Delta}}^{s/2}
    \pa{\Psi^{(s)}\circ F}.
\end{align}
Here and below, composition with $F$ acts on both arguments of a field.
The M\"obius map \eqref{ex:Mobius} and the field transformation \eqref{ex:Finite} provide a finite realization of the conformal symmetry identified in Ref.~\cite{Lupsasca2025} for stationary, axisymmetric spin-$s$ perturbations of Kerr.

We now check the infinitesimal generators.
To this end, let $F(W)=W+\epsilon\xi(W)+\mathcal{O}\pa{\epsilon^2}$ and define $X_\xi=\xi\pd_W+\bar\xi\pd_{\bar W}$.
Differentiating Eq.~\eqref{ex:Finite} at $\epsilon=0$ gives
\begin{align}
    H_\xi^{(s)}=X_\xi+\frac12\operatorname{Re}\xi'+\frac{s}{2}X_\xi\log\Delta.
\end{align}
The choices $\xi=1,W,W^2$ reproduce the generators $H_+,H_0,H_-$ of Ref.~\cite{Lupsasca2025}, respectively.
Suppressing their spin labels, we have
\begin{align}
    \label{ex:Algebra}
    \br{H_0,H_\pm}=\mp H_\pm,\qquad \br{H_+,H_-}=2H_0.
\end{align}
See Appendix~\ref{app:generators} for their Boyer-Lindquist expressions and the relation of their Casimir to Eq.~\eqref{ex:Teukolsky}.
The finite transformations thus provide a geometric interpretation of the generators found in Ref.~\cite{Lupsasca2025}.

There is a second, infinite-dimensional symmetry of the system.
To exhibit it, we write the action in terms of $\chi_s$, dropping the boundary term $\tfrac14\int\ed^2W\,\pd_\rho(\chi_s^2)$ from Eq.~\eqref{ex:Action}.
The resulting functional is
\begin{align}
    I_s[\chi_s]=\frac12\int_{\mathcal U}\ed^2W\,
    \br{\rho(\pd\chi_s)^2+\frac{s^2}{\rho}\chi_s^2}.
\end{align}
For any $h_s$ satisfying $\mathcal{D}_s h_s=0$, the translation $\chi_s\mapsto\chi_s+\lambda h_s$ changes this action by a boundary term,
\begin{align}
    &I_s[\chi_s+\lambda h_s]-I_s[\chi_s]\nonumber\\
    &\qquad=\lambda\int_{\pd\mathcal U}\rho
    \pa{\chi_s+\frac{\lambda}{2}h_s}\pd_n h_s\,\ed\ell,
\end{align}
where $\pd_n$ denotes the outward normal derivative.
Only $h_s$ was assumed to obey the field equation.
Thus superposition acts off shell as a variational symmetry, shifting the physical field by $\lambda\Delta^{-s/2}h_s$.
These translations commute, and a M\"obius transformation sends $h_s$ to $|F'|^{1/2}(h_s\circ F)$.
Together, the transformations therefore generate the Lie algebra
\begin{align}
    \label{ex:Extension}
    \mathfrak{sl}(2,\mathbb{R})\ltimes\ker\mathcal{D}_s.
\end{align}
This provides the infinite-dimensional extended Love algebra for Kerr perturbations.
It generalizes the Schr\"odinger algebra of static Schwarzschild perturbations found in Ref.~\cite{BenAchour2022}.
Boundary conditions, however, restrict the allowed transformations.
In particular, a shift singular at the horizon does not preserve the space of regular tides.

Now let us ask how does the symmetry distinguish an applied tide from its response?
In the coordinates $R=\sqrt{\rho^2+z^2}$ and $X=z/R$~\cite{Lupsasca2025}, a basis of dilatation eigenstates is
\begin{align}
    \psi_h^{(s)}&=\Delta^{-s/2}R^hP_\ell^{|s|}(X),\\
    \label{ex:Weights}
    H_0\psi_h^{(s)}&=\pa{h+\tfrac12}\psi_h^{(s)},
\end{align}
where $h=\ell,\,-\ell-1$.
Since $R\sim r$ and $X\to x$ at large $r$, the two weights $\pm(\ell+\tfrac12)$ precisely distinguish the asymptotic powers in Eq.~\eqref{ex:Legendre}.
Indeed, $H_0$ approaches $r\pd_r+s+\tfrac12$ at large $r$, although the Boyer-Lindquist modes need not diagonalize it at finite $r$.

In fact, every regular Boyer-Lindquist mode is a \emph{finite} sum of positive-weight eigenstates.
To see this, set $j=|s|$ and let $p_{\ell j}$ be the $j$th derivative of the Legendre polynomial $P_\ell$.
The regular mode of $\chi_s$ then takes the form
\begin{align}
    \label{ex:Polynomial}
    P_\ell^j(u)P_\ell^j(x)\propto\rho^j p_{\ell j}(u)p_{\ell j}(x).
\end{align}
By parity and symmetry under $u\leftrightarrow x$, the product of polynomials depends only on $ux=z/\kappa$ and $u^2+x^2=1+R^2/\kappa^2$.
Hence Eq.~\eqref{ex:Polynomial} is a polynomial in $\rho$ and $z$.
Since $\mathcal{D}_s$ lowers the degree of homogeneity by one, it must annihilate each homogeneous piece separately.
It follows that a piece of degree $h\geq j$ gives a mode of weight $h+\tfrac12$ upon restoring $\Delta^{-s/2}$.
The leading term of the decaying branch of $\chi_s$ is proportional to $R^{-\ell-1}P_\ell^j(X)$ and carries weight $-\ell-\tfrac12$.
No such term can occur in the finite sum of positive-weight modes selected by horizon regularity.
It follows that the Love number vanishes, i.e., $k_{\ell s}=0$.

\par\smallskip\noindent\textbf{Breakdown of the Love symmetry.}---\ignorespaces
We can now ask which transformations survive for a general Fourier mode.
Let $K=(r^2+a^2)\Omega-am$.
The Fourier labels enter the Teukolsky operator only through a potential~\cite{Teukolsky1973},
\begin{align}
    \label{ex:Breaking}
    \mathcal{T}_{\Omega,m}^{(s)}-\mathcal{T}_{0,0}^{(s)}
    &=\frac{K^2}{\Delta}+2am\Omega-a^2\Omega^2\pa{1-x^2}
    \nonumber\\
    &\quad-\frac{m^2+2smx}{1-x^2}-2sa\Omega x
    \nonumber\\
    &\quad+2is\pa{2r\Omega-\frac{yK}{\Delta}}.
\end{align}
By Eq.~\eqref{ex:Reduction}, the mode equation follows from
\begin{align}
    S^{(s)}_{\Omega,m}&=S_s+\frac12\int\ed^2W\,V^{(s)}_{\Omega,m}\phi_s^2,\\
    V^{(s)}_{\Omega,m}&=-\frac{\mathcal{T}_{\Omega,m}^{(s)}-\mathcal{T}_{0,0}^{(s)}}{D}.
\end{align}
For complex $V$, this is a complex quadratic functional whose variation gives the mode equation.
We suppress the indices on $V$ below.

Under the transformation \eqref{ex:Map}--\eqref{ex:Pullback}, the change in the action acquires a second term,
\begin{align}
    &\Delta_F S^{(s)}_{\Omega,m}-\Delta_F S_s\nonumber\\
    &\qquad=\frac12\int_{\mathcal U}\ed^2W\,
    \br{|F'|^2(V\circ F)-V}\widetilde\phi_s^2.
\end{align}
For a real M\"obius map, $\Delta_F S_s=0$.
Since $\operatorname{Im} F=|F'|\rho$, the map is a symmetry if and only if
\begin{align}
    \label{ex:Invariance}
    \mathcal V\circ F=\mathcal V,\qquad \mathcal V=\rho^2V.
\end{align}
Geometrically, wherever $V\ne0$, the map must preserve both Eq.~\eqref{ex:Hyperbolic} and the metric
\begin{align}
    \ed s_V^2=|V|\ed W\,\ed\bar W,\qquad
    K_V=-\frac{(\pd_\rho^2+\pd_z^2)\log|V|}{2|V|},
\end{align}
as well as the phase of $V$.
Now, the M\"obius group acts transitively on the upper half-plane, so the entire group survives only if $\mathcal V$ is constant.

For $\Omega\ne0$, we have $V\to-\Omega^2$ at large $r$ and hence $\mathcal V\sim-\Omega^2\rho^2$ at fixed polar angle away from the axis.
For $\Omega=0$, Eq.~\eqref{ex:Breaking} gives
\begin{align}
    \label{ex:Potential}
    \mathcal V={}&m^2\br{1-\frac{M^2(1-x^2)}{D}}\nonumber\\
    &+\frac{2sm}{D}\br{x\Delta-iay(1-x^2)}.
\end{align}
This too is nonconstant for $m\ne0$.
Thus either frequency or azimuthal dependence breaks the full conformal symmetry.
This explains why the preceding selection rule places no constraint on the stationary, nonaxisymmetric response of Kerr~\cite{LeTiecCasals2021,LeTiec2021}.
In particular, a nonzero dissipative response is compatible with vanishing conservative Love numbers~\cite{Chia2021,Charalambous2021a}.
Symmetry breaking alone determines neither part of the response.

How is this symmetry-based argument reconcilable with the fermionic TLNs?
For $s=\pm\tfrac12$, the inverse-square potential in Eq.~\eqref{ex:Action} vanishes, so the formal $(\Omega,m)=(0,0)$ equation has an even larger, local conformal symmetry.
Yet there is no such spinor harmonic.
Every physical fermionic mode has $m\ne0$ and hence lies outside the sector protected by Eq.~\eqref{ex:Weights}.
This is again consistent with the nonzero fermionic Love numbers found in Ref.~\cite{Chakraborty2026}.

\par\smallskip\noindent\textbf{Relation to previous constructions.}---\ignorespaces
Remarkably, the symmetry of Eq.~\eqref{ex:Finite} has a one-dimensional analogue in the Schr\"odinger symmetry of static Schwarzschild perturbations~\cite{BenAchour2022}.
In turn, this Schr\"odinger symmetry arises in the mechanics of Schwarzschild-(A)dS black holes~\cite{BenAchour2021a,BenAchour2023a,BenAchour2023b} and in homogeneous cosmology~\cite{BenAchour2019,BenAchour2020,BenAchour2021b}.
Our construction extends these one-dimensional mechanical symmetries to a two-dimensional field theory in which the transformations act before separation of variables.

Let us now compare our construction to the familiar ladder symmetries~\cite{Hui2022,BerensEtAl2025,Charalambous2022,Hui2022NZ}.
Horizontal symmetries act at fixed $\ell$ and constrain the allowed radial profiles subject to boundary conditions.
By contrast, vertical symmetries relate different multipoles and propagate a regular seed solution up the ladder.
Interestingly, our algebra contains a particularly simple vertical generator, the axial boost
\begin{align}
    \label{ex:Boost}
    B^{(s)}&=H_-^{(s)}-\kappa^2H_+^{(s)}\nonumber\\
    &=x\Delta\pd_r-y\pa{1-x^2}\pd_x+(s+1)yx.
\end{align}
The Legendre recurrences show that it connects each multipole $\ell$ only to its neighbors $\ell\pm1$ in Eq.~\eqref{ex:Separation}.
For $s=0$, its vector part agrees up to normalization with $J_{01}$ in Eq.~(25b) of Ref.~\cite{Hui2022NZ} and, for $a=0$, with $K_3$ in Ref.~\cite{BerensEtAl2025}.
For higher spins, the vector parts still agree in Schwarzschild, but the field weights and differential maps depend on the representation (App.~F of Ref.~\cite{BerensEtAl2025}).

Remarkably, this boost survives for stationary scalar perturbations even when $m\ne0$.
Let $X_B$ be the vector part of Eq.~\eqref{ex:Boost}.
Both $D$ and $1-x^2$ have the same logarithmic derivative $2yx$ along $X_B$.
Hence the first line of Eq.~\eqref{ex:Potential} is invariant.
Differentiating the second line gives
\begin{align}
    X_B\mathcal V=-\frac{2sm\,\Delta(1-x^2)}{D}(y+iax).
\end{align}
Thus the scalar ladder survives at fixed $m$, while the spin-dependent terms break it for $sm\ne0$.
Even in the scalar case, dilatations fail the test \eqref{ex:Invariance} for $m\ne0$.
Let us now turn to the nonlinear realization of the Love symmetry.

\par\smallskip\noindent\textbf{Nonlinear Love symmetry.}---\ignorespaces
In the static, axisymmetric sector, the vacuum Einstein equations reduce to the same flat-space Laplace equation that governs scalar perturbations~\cite{Combaluzier2025}.
Let us investigate whether this symmetry survives when the black hole rotates.
Consider the stationary, axisymmetric vacuum metric in Weyl-Papapetrou form,
\begin{align}
    \label{ex:Metric}
    \ed s^2={}&-f\pa{\ed t-\omega\ed\phi}^2\nonumber\\
    &+f^{-1}\br{e^{2\gamma}\pa{\ed\rho^2+\ed z^2}+\rho^2\ed\phi^2}.
\end{align}
The squared norm $-f$ of the stationary Killing field and its twist potential $\chi$ combine into the Ernst potential $\mathcal{E}=f+i\chi$, which obeys
\begin{align}
    \label{ex:Ernst}
    (\operatorname{Re}\mathcal{E})\Delta_3\mathcal{E}=\nabla\mathcal{E}\cdot\nabla\mathcal{E},
\end{align}
where $\nabla=(\pd_\rho,\pd_z)$ and $\Delta_3=\pd_\rho^2+\rho^{-1}\pd_\rho+\pd_z^2$.
Given $\mathcal{E}$, the functions $\omega$ and $\gamma$ follow locally by quadrature (Apps.~\ref{app:ernstsystem} and \ref{app:reconstruction}).

In general, the twist couples the two real equations in Eq.~\eqref{ex:Ernst}.
For the distorted Kerr family studied in Refs.~\cite{Gounis2025,Shoom2015}, however, one can still isolate a harmonic potential in the fully nonlinear theory.
In prolate coordinates $(u,x)=\pa{(r-M)/\kappa,\cos\theta}$, write
\begin{subequations}
\labelformat{equation}{\theparentequation}
\begin{align}
    \label{ex:Ansatz}
    \mathcal{E}&=e^{2U}\frac{A-B}{A+B},\\
    A&=u(1+\ma\mb)+ix(\mb-\ma),\\
    B&=(1-i\ma)(1-i\mb).
\end{align}
\end{subequations}
Here $U$, $\ma$, and $\mb$ are real.
The ansatz solves Eq.~\eqref{ex:Ernst} provided $U$ satisfies the linear harmonic equation
\begin{align}
    \label{ex:Harmonicity}
    \mathcal{L} U&=0,\qquad \mathcal{L}=D\Delta_3
\end{align}
while
\begin{align}
    \label{ex:Auxiliaries}
    \ed\ma&=\ma\,\Theta_{\ma}[U],\qquad
    \ed\mb=\mb\,\Theta_{\mb}[U].
\end{align}
The two one-forms in Eq.~\eqref{ex:Auxiliaries} are linear in $\ed U$ and closed whenever $\mathcal{L} U=0$ (App.~\ref{app:ernstsystem}).
Writing the equations in this form also allows $\ma=\mb=0$, which corresponds to the static limit.

The linearity of these one-forms is the key to the nonlinear symmetry.
For any harmonic function $h$, define
\begin{align}
    \mathsf A[h]=\int_{p_*}^{p}\Theta_{\ma}[h],\qquad
    \mathsf B[h]=\int_{p_*}^{p}\Theta_{\mb}[h].
\end{align}
On a simply connected patch the integrals are independent of the path, and the common base point fixes their additive constants.
It follows at once that the harmonic translation
\begin{align}
    \label{ex:Translation}
    T_h\colon\quad U&\mapsto U+h,\qquad
    \ma\mapsto\ma e^{\mathsf A[h]},\qquad
    \mb\mapsto\mb e^{\mathsf B[h]}
\end{align}
preserves Eqs.~\eqref{ex:Harmonicity} and \eqref{ex:Auxiliaries}.
Moreover, $T_{h_2}T_{h_1}=T_{h_1+h_2}$.
Note that these translations act additively on $U$ but nonlinearly on the geometry.

The finite conformal transformations \eqref{ex:Mobius}--\eqref{ex:Finite} lift to the same family of solutions.
By Eq.~\eqref{ex:Finite} with $s=0$, the function $U_F=|F'|^{1/2}(U\circ F)$ is harmonic.
So is the difference $h_F=U_F-U$.
Applying Eq.~\eqref{ex:Translation} with this field-dependent shift gives
\begin{align}
    \label{ex:Lift}
    \widetilde U=U_F,\qquad
    \widetilde\ma=\ma e^{\mathsf A[h_F]},\qquad
    \widetilde\mb=\mb e^{\mathsf B[h_F]}.
\end{align}
Successive differences telescope, so the transformations compose just as they do on $U$.
Let $\mathcal C_F$ denote the lift \eqref{ex:Lift}.
Linearity implies $\mathcal C_F T_h\mathcal C_F^{-1}=T_{|F'|^{1/2}(h\circ F)}$.
This realizes the scalar algebra \eqref{ex:Extension} on the reduced field equations of the distorted Kerr family.
The conformal symmetry identified here acts on the Weyl coordinates and should be distinguished from the target-space $\mathsf{SL}(2,\mathbb{R})$ symmetry of the Ernst equation discussed in Ref.~\cite{Gounis2025}.
Crucially, the factor $|F'|^{1/2}$ reflects the three-dimensional origin of the axisymmetric Laplace equation.

\par\smallskip\noindent\textbf{Nonlinear Kerr Love numbers.}---\ignorespaces
The undistorted Kerr solution corresponds to $U=0$ and $\ma=-\mb=-\alpha$, where $\alpha=a/(M+\kappa)$.
It is fixed by Eq.~\eqref{ex:Lift}.
To turn on an external tide, we apply a harmonic translation,
\begin{align}
    \label{ex:Dressing}
    (0,-\alpha,\alpha)\xrightarrow{\ T_h\ }
    \pa{h,-\alpha e^{\mathsf A[h]},\alpha e^{\mathsf B[h]}}.
\end{align}
Substitution into Eq.~\eqref{ex:Ansatz} gives the exact Ernst potential $\mathcal{E}_h=e^{2h}(A_h-B_h)/(A_h+B_h)$.
We reconstruct the remaining metric functions and discuss regularity in App.~\ref{app:reconstruction}.

Does this nonlinear map excite a decaying multipole?
In the vacuum region between the horizon and the distant sources, let us expand the distortion potential $U$ as
\begin{align}
    U=\sum_{\ell\geq0}\br{A_\ell P_\ell(u)+B_\ell Q_\ell(u)}P_\ell(x).
\end{align}
In the overlap region $M\ll r\ll\mathcal R_{\rm ext}$, the two branches behave as $r^\ell$ and $r^{-\ell-1}$.
At the horizon, each $Q_\ell(u)$ diverges logarithmically.
Projecting onto $P_\ell(x)$ shows that regularity of $U$ requires $B_\ell=0$ for every $\ell$.
The coefficient $B_\ell$ is itself a conserved charge of the scalar shift symmetry~\cite{Combaluzier2025}.
Indeed, for $U_\ell=A_\ell P_\ell+B_\ell Q_\ell$, the shift $U_\ell\mapsto U_\ell+\lambda P_\ell$ yields the Wronskian
\begin{align}
    \mathcal Q_\ell=(u^2-1)\pa{U_\ell\pd_u P_\ell-P_\ell\pd_u U_\ell}=B_\ell.
\end{align}
For smooth $U_\ell$, this charge vanishes at $u=1$.

Every harmonic translation smooth on the horizon preserves $B_\ell=0$, irrespective of its amplitude.
For example, consider a quadrupole of amplitude $\epsilon$,
\begin{align}
    \label{ex:Quadrupole}
    h_2&=\frac{\epsilon}{\kappa^2}\pa{z^2-\frac{\rho^2}{2}}
    =\frac{\epsilon}{2}\pa{3u^2x^2-u^2-x^2+1}\nonumber\\
    &=\frac{2\epsilon}{3}P_2(u)P_2(x)+\frac{\epsilon}{3}.
\end{align}
Choosing the primitives to vanish at the north endpoint $(u,x)=(1,1)$ of the horizon gives
\begin{align}
    \label{ex:Distortion}
    U_\epsilon&=h_2,\nonumber\\
    \ma_\epsilon&=-\alpha e^{2\epsilon(ux+1)(u-x)},\qquad
    \mb_\epsilon=\alpha e^{2\epsilon(1-ux)(u+x)}.
\end{align}
As usual for distorted black holes, we restrict the solution to a vacuum region in which the geometry is regular.
Although $U_\epsilon$ is linear in $\epsilon$, the two exponentials generate terms of all orders in the metric.
Since $h_2$ is homogeneous of degree two, the dilatation $F_\lambda(W)=\lambda W$ with $\lambda>0$ acts on the exact family \eqref{ex:Distortion} by $\epsilon\mapsto\lambda^{5/2}\epsilon$.
Thus the linear weight $5/2$ persists at finite amplitude.

For the quadrupole \eqref{ex:Quadrupole}, the only nonzero coefficients are $A_0=\epsilon/3$ and $A_2=2\epsilon/3$.
In particular, $B_2=0$ exactly.
The constant term simply reflects the change from spherical Weyl coordinates to prolate coordinates.
Thus, the applied tide can be varied without generating an independent decaying multipole of $U$.
This explains the nonlinear cancellation found in the distorted Kerr family~\cite{Gounis2025} and extends the nonlinear Love symmetry of the static Weyl sector~\cite{Combaluzier2025}.
As anticipated, this infinite-dimensional symmetry acts as a solution-generating map that dresses Kerr with stationary, axisymmetric tides of finite amplitude while preserving the vanishing of the nonlinear Kerr TLNs.

\begingroup
\setlength{\parskip}{0pt}
To conclude, let us stress that the distorted Kerr family considered here does not exhaust the stationary, axisymmetric deformations of Kerr.
Whether the symmetry extends beyond this family remains an interesting open question.
Finally, a natural next step would be to extend this symmetry to Einstein-Maxwell theory and investigate its implications for the linear response of charged black holes~\cite{Pereniguez2026,Chakraborty2026KN} and the cubic response of Reissner-Nordstr\"om black holes~\cite{Zhang2026}.\par
\endgroup

\begin{acknowledgments}
\par\smallskip\noindent\textbf{Acknowledgments.}---\ignorespaces
This work was supported in part by NSF grant AST-2307888, the NSF CAREER award PHY-2340457, and the Simons Foundation award SFI-MPS-BH-00012593.
\end{acknowledgments}

\par\smallskip\noindent\textbf{AI Use Disclosure.}---\ignorespaces
We derived the main results by hand and wrote the original draft ourselves.
We asked OpenAI Codex (GPT-6) to check our calculations and edit the prose for clarity.

\renewcommand{\bibpreamble}{\raggedright}

\onecolumngrid
\clearpage
\appendix
\setcounter{secnumdepth}{2}

\begin{center}
    {\large\bfseries Supplementary Material}
\end{center}

\section{Love generators in Boyer-Lindquist coordinates}
\label{app:generators}

We first derive the three generators of Ref.~\cite{Lupsasca2025} from the finite transformation \eqref{ex:Finite}.
Inverting the Jacobian of Eq.~\eqref{ex:Weyl} gives
\begin{align}
    \label{ex:Jacobian}
    \pd_z=\frac{x\Delta\pd_r+y(1-x^2)\pd_x}{D},\qquad
    \pd_\rho=\frac{\rho}{D}\pa{y\pd_r-x\pd_x}.
\end{align}
On the hyperbolic plane, the Killing vectors associated with $\xi=1,W,W^2$ are
\begin{align}
    X_+=\pd_z,\qquad X_0=z\pd_z+\rho\pd_\rho,\qquad
    X_-= \pa{z^2-\rho^2}\pd_z+2z\rho\pd_\rho.
\end{align}
These act directly on $\phi_s$.
Since $\phi_s=\mathcal P_s\Psi^{(s)}$ with $\mathcal P_s=\sqrt{\rho}\,\Delta^{s/2}$, the corresponding operators on $\Psi^{(s)}$ are $H_i^{(s)}=\mathcal P_s^{-1}X_i\mathcal P_s$.
Using Eq.~\eqref{ex:Jacobian}, we obtain
\begin{subequations}
\labelformat{equation}{\theparentequation}
\begin{align}
    \label{ex:Generators}
    H_+^{(s)}&=\frac{x\Delta\pd_r+y(1-x^2)\pd_x+syx}{D},\\
    H_0^{(s)}&=\frac{y\Delta\pd_r+\kappa^2x(1-x^2)\pd_x+s\kappa^2x^2}{D}+s+\frac12,\\
    H_-^{(s)}&=\frac{\kappa^2x\Delta\pd_r-y(1-x^2)(\Delta-\kappa^2x^2)\pd_x+s\kappa^2yx}{D}
    +x\Delta\pd_r+(s+1)yx.
\end{align}
\end{subequations}
These are Eqs.~(7a)--(7c) of Ref.~\cite{Lupsasca2025}.
The commutators \eqref{ex:Algebra} follow immediately by conjugation, as does the Casimir
\begin{align}
    \mathcal C^{(s)}=-\pa{H_0^{(s)}}^2+\frac12\pa{H_+^{(s)}H_-^{(s)}+H_-^{(s)}H_+^{(s)}}
    =-\mathcal P_s^{-1}\rho^2\pa{\pd_z^2+\pd_\rho^2}\mathcal P_s.
\end{align}
Thus the equation of motion of $\phi_s$ derived from Eq.~\eqref{ex:Action} is equivalent to $\pa{\mathcal C^{(s)}+s^2-\tfrac14}\Psi^{(s)}=0$, in agreement with Eq.~(10) of Ref.~\cite{Lupsasca2025}.
Finally, the factors of $D$ in the denominators of Eq.~\eqref{ex:Generators} cancel in the combination
\begin{align}
    H_-^{(s)}-\kappa^2H_+^{(s)}
    =x\Delta\pd_r-y(1-x^2)\pd_x+(s+1)yx,
\end{align}
which gives the axial boost \eqref{ex:Boost}.

\section{Ernst equation and the distorted Kerr family}
\label{app:ernstsystem}

For the metric \eqref{ex:Metric}, the real and imaginary parts of the vacuum Ernst equation \eqref{ex:Ernst} read
\begin{align}
    \label{ex:Components}
    f\Delta_3 f=(\nabla f)^2-(\nabla\chi)^2,\qquad
    f\Delta_3\chi=2\nabla f\cdot\nabla\chi.
\end{align}
We choose the sign of the twist potential so that positive $a$ gives positive Kerr angular momentum.
With subscripts denoting partial derivatives, the first-order equations for $\omega$ and $\gamma$ are
\begin{subequations}
\labelformat{equation}{\theparentequation}
\begin{align}
    \label{ex:Quadratures}
    \omega_\rho&=\frac{\rho}{f^2}\chi_z,&
    \omega_z&=-\frac{\rho}{f^2}\chi_\rho,\\
    \gamma_\rho&=\frac{\rho}{4f^2}\pa{f_\rho^2-f_z^2+\chi_\rho^2-\chi_z^2},&
    \gamma_z&=\frac{\rho}{2f^2}\pa{f_\rho f_z+\chi_\rho\chi_z}.
\end{align}
\end{subequations}
Equation~\eqref{ex:Components} guarantees equality of the mixed partial derivatives of both functions.

To specialize to Eq.~\eqref{ex:Ansatz}, recall that $\rho=\kappa\sqrt{(u^2-1)(1-x^2)}$, $z=\kappa ux$, and $D=\kappa^2(u^2-x^2)$.
In these coordinates, the equation for the distortion potential becomes
\begin{align}
    \label{ex:Laplacian}
    \mathcal{L} U=0,\qquad \mathcal{L}=\pd_u\br{\pa{u^2-1}\pd_u}+\pd_x\br{\pa{1-x^2}\pd_x}.
\end{align}
The one-forms entering Eq.~\eqref{ex:Auxiliaries} are
\begin{subequations}
\begin{align}
    \Theta_{\ma}[U]&=\frac{2}{u-x}\Big\{
    \br{(ux-1)U_u+(1-x^2)U_x}\ed u
    +\br{-(u^2-1)U_u+(ux-1)U_x}\ed x\Big\},\\
    \Theta_{\mb}[U]&=-\frac{2}{u+x}\Big\{
    \br{(ux+1)U_u+(1-x^2)U_x}\ed u
    +\br{-(u^2-1)U_u+(ux+1)U_x}\ed x\Big\}.
\end{align}
\end{subequations}
Differentiation gives the integrability conditions in a useful form,
\begin{align}
    \ed\Theta_{\ma}[U]=-\frac{2\mathcal{L} U}{u-x}\ed u\wedge\ed x,\qquad
    \ed\Theta_{\mb}[U]=\frac{2\mathcal{L} U}{u+x}\ed u\wedge\ed x.
\end{align}
Hence both one-forms are closed for harmonic $U$.
Substitution of Eqs.~\eqref{ex:Auxiliaries} and \eqref{ex:Laplacian} into Eq.~\eqref{ex:Ansatz} then verifies Eq.~\eqref{ex:Ernst}.

\section{Reconstruction of the distorted Kerr metric}
\label{app:reconstruction}

Given $(U,\ma,\mb)$, taking the real and imaginary parts of Eq.~\eqref{ex:Ansatz} yields
\begin{align}
    f=e^{2U}\frac{|A|^2-|B|^2}{|A+B|^2},\qquad
    \chi=2e^{2U}\frac{\operatorname{Im}(A\bar B)}{|A+B|^2}.
\end{align}
On a simply connected patch with $f>0$, Eq.~\eqref{ex:Quadratures} integrates to
\begin{align}
    \omega(p)&=\omega(p_*)+\int_{p_*}^{p}\frac{\rho}{f^2}\pa{\chi_z\ed\rho-\chi_\rho\ed z},\\
    \gamma(p)&=\gamma(p_*)+\int_{p_*}^{p}\frac{\rho}{4f^2}
    \br{\pa{f_\rho^2-f_z^2+\chi_\rho^2-\chi_z^2}\ed\rho+2\pa{f_\rho f_z+\chi_\rho\chi_z}\ed z}.
\end{align}
The integration constants depend on the normalization of the Killing coordinates and must be compatible with regularity on the axis.
At an ergosurface, $f=0$, one must continue the metric in a regular representation.
In particular, $\gamma$ need not admit a globally real logarithmic parametrization.

For the Kerr seed, let $r=M+\kappa u$ and $\Sigma=r^2+a^2x^2$.
Setting $(U,\ma,\mb)=(0,-\alpha,\alpha)$ in Eq.~\eqref{ex:Ansatz} gives
\begin{subequations}
\begin{gather}
    \mathcal{E}_0=1-\frac{2M}{r+iax},\qquad
    f_0=1-\frac{2Mr}{\Sigma},\qquad
    \chi_0=\frac{2Max}{\Sigma},\\
    \omega_0=-\frac{2Mar(1-x^2)}{\Sigma f_0},\qquad
    e^{2\gamma_0}=\frac{\Sigma f_0}{D}.
\end{gather}
\end{subequations}
These expressions reproduce the Kerr metric and fix the sign of $\chi$.
Replacing the seed by Eq.~\eqref{ex:Dressing} in the same reconstruction gives the distorted metric without an expansion in either the spin or the tidal amplitude.

\subsection{Expansion in the tidal amplitude}

To make the nonlinear dependence on the applied field explicit, set $h=\epsilon v$, $p=\mathsf A[v]$, and $q=\mathsf B[v]$.
The symbol $p$ now denotes a function of $(u,x)$ instead of an integration endpoint.
We expand each field in powers of $\epsilon$, with no factorials in the definition of its coefficients.
Equation~\eqref{ex:Dressing} then gives
\begin{align}
    U=\epsilon v,\qquad
    \ma=-\alpha\sum_{n=0}^\infty\frac{\epsilon^np^n}{n!},\qquad
    \mb=\alpha\sum_{n=0}^\infty\frac{\epsilon^nq^n}{n!}.
\end{align}
Writing $A=\sum_{n\geq0}\epsilon^n\mathcal A_n$ and $B=\sum_{n\geq0}\epsilon^n\mathcal B_n$, we find
\begin{align}
    \mathcal A_n&=u\br{\delta_{n0}-\frac{\alpha^2(p+q)^n}{n!}}+ix\frac{\alpha(p^n+q^n)}{n!},\\
    \mathcal B_n&=\delta_{n0}+\frac{\alpha^2(p+q)^n}{n!}+i\frac{\alpha(p^n-q^n)}{n!}.
\end{align}
Let $N_n=\mathcal A_n-\mathcal B_n$, $S_n=\mathcal A_n+\mathcal B_n$, and $(A-B)/(A+B)=\sum_{n\geq0}\epsilon^n L_n$.
Series division gives the recursion
\begin{align}
    L_0=\frac{N_0}{S_0},\qquad
    L_n=\frac{1}{S_0}\pa{N_n-\sum_{j=1}^n S_jL_{n-j}}\qquad(n\geq1).
\end{align}
Multiplication by $e^{2\epsilon v}$ now yields
\begin{gather}
    \mathcal{E}_n=\sum_{j=0}^n\frac{(2v)^j}{j!}L_{n-j},\qquad
    f_n=\operatorname{Re}\mathcal{E}_n,\qquad \chi_n=\operatorname{Im}\mathcal{E}_n,\\
    \mathcal{E}_0=L_0,\qquad \mathcal{E}_1=L_1+2vL_0,\qquad
    \mathcal{E}_2=L_2+2vL_1+2v^2L_0.
\end{gather}
For the quadrupole of Eq.~\eqref{ex:Distortion}, the required functions are
\begin{align}
    v=\tfrac12(3u^2x^2-u^2-x^2+1),\qquad p=2(ux+1)(u-x),\qquad q=2(1-ux)(u+x).
\end{align}
Both polynomial primitives vanish at $(u,x)=(1,1)$, where their values are understood by continuity.

The local field equations admit arbitrary harmonic shifts.
A regular black hole, however, requires that $U$ be smooth on the horizon rod.
Moreover, the absence of conical singularities on both segments of the axis requires $U(1,1)=U(1,-1)$~\cite{Shoom2015,Gounis2025}.
The quadrupole \eqref{ex:Quadrupole} satisfies this condition since $U_\epsilon(1,\pm1)=\epsilon$.

The exact solution need only be regular in the vacuum region between the black hole and the external sources.
Indeed, on the equatorial plane $x=0$, Eqs.~\eqref{ex:Ansatz} and~\eqref{ex:Distortion} give
\begin{align}
    A+B=u+1-(u-1)\alpha^2e^{4\epsilon u}.
\end{align}
For $\epsilon>0$ and $\alpha\ne0$, this expression vanishes at some $u_*>1$, where $A-B=-4u_*/(u_*-1)\ne0$.
The vacuum region must therefore end before this pole of the Ernst potential.

It remains to reconstruct $\omega_n$ and $\gamma_n$.
Writing $f^{-2}=\sum_{n\geq0}\epsilon^n F_n$, we have
\begin{align}
    F_0=\frac{1}{f_0^2},\qquad F_1=-\frac{2f_1}{f_0^3},\qquad
    F_2=\frac{3f_1^2}{f_0^4}-\frac{2f_2}{f_0^3}.
\end{align}
Define the linear one-form $T$ and symmetric bilinear one-form $G$ by
\begin{align}
    T[v]&=\rho\pa{v_z\ed\rho-v_\rho\ed z},\\
    G[v,w]&=\frac{\rho}{4}\br{\pa{v_\rho w_\rho-v_z w_z}\ed\rho+\pa{v_\rho w_z+v_z w_\rho}\ed z}.
\end{align}
With $G_{ij}=G[f_i,f_j]+G[\chi_i,\chi_j]$, Eq.~\eqref{ex:Quadratures} takes the same form at every order,
\begin{align}
    \ed\omega_n=\sum_{i+j=n}F_iT[\chi_j],\qquad
    \ed\gamma_n=\sum_{i+j+k=n}F_iG_{jk}.
\end{align}
In particular, the first two orders are
\begin{subequations}
\begin{align}
    \ed\omega_1&=F_0T[\chi_1]+F_1T[\chi_0],&
    \ed\gamma_1&=2F_0G_{01}+F_1G_{00},\\
    \ed\omega_2&=F_0T[\chi_2]+F_1T[\chi_1]+F_2T[\chi_0],&
    \ed\gamma_2&=F_0(2G_{02}+G_{11})+2F_1G_{01}+F_2G_{00}.
\end{align}
\end{subequations}
Integrating with the prescribed boundary normalization determines each coefficient.
To recover the metric through second order, use
\begin{align}
    f^{-1}&=f_0^{-1}\br{1-\epsilon\frac{f_1}{f_0}+\epsilon^2\pa{\frac{f_1^2}{f_0^2}-\frac{f_2}{f_0}}}+\mathcal{O}\pa{\epsilon^3},\\
    e^{2\gamma}&=e^{2\gamma_0}\br{1+2\epsilon\gamma_1+\epsilon^2\pa{2\gamma_2+2\gamma_1^2}}+\mathcal{O}\pa{\epsilon^3}
\end{align}
in the exact expressions
\begin{align}
    g_{tt}=-f,\qquad g_{t\phi}=f\omega,\qquad
    g_{\phi\phi}=\frac{\rho^2}{f}-f\omega^2,\qquad
    g_{\rho\rho}=g_{zz}=\frac{e^{2\gamma}}{f}.
\end{align}
For example, the second-order coefficient of $g_{t\phi}$ contains $f_1\omega_1$ even if the applied potential is exactly linear in $\epsilon$.
Terms of this kind are fixed by lower orders and must be accounted for when matching the metric to an induced multipole.


\begin{thebibliography}{99}
\renewcommand{\bibliography}[1]{}
\interlinepenalty=10000

\bibitem{Carter1971}
B.~Carter,
``Axisymmetric Black Hole Has Only Two Degrees of Freedom,''
\href{https://doi.org/10.1103/PhysRevLett.26.331}{\textit{Phys. Rev. Lett.} \textbf{26} (1971) 331--333}.

\bibitem{Binnington2009}
T.~Binnington and E.~Poisson,
``Relativistic theory of tidal Love numbers,''
\href{https://doi.org/10.1103/PhysRevD.80.084018}{\textit{Phys. Rev. D} \textbf{80} (2009) 084018},
\href{https://arxiv.org/abs/0906.1366}{\texttt{arXiv:0906.1366 [gr-qc]}}.

\bibitem{Damour2009}
T.~Damour and A.~Nagar,
``Relativistic tidal properties of neutron stars,''
\href{https://doi.org/10.1103/PhysRevD.80.084035}{\textit{Phys. Rev. D} \textbf{80} (2009) 084035},
\href{https://arxiv.org/abs/0906.0096}{\texttt{arXiv:0906.0096 [gr-qc]}}.

\bibitem{Kol2012}
B.~Kol and M.~Smolkin,
``Black hole stereotyping: Induced gravito-static polarization,''
\href{https://doi.org/10.1007/JHEP02(2012)010}{\textit{JHEP} \textbf{02} (2012) 010},
\href{https://arxiv.org/abs/1110.3764}{\texttt{arXiv:1110.3764 [hep-th]}}.

\bibitem{Landry2015}
P.~Landry and E.~Poisson,
``Tidal deformation of a slowly rotating material body. External metric,''
\href{https://doi.org/10.1103/PhysRevD.91.104018}{\textit{Phys. Rev. D} \textbf{91} (2015) 104018},
\href{https://arxiv.org/abs/1503.07366}{\texttt{arXiv:1503.07366 [gr-qc]}}.

\bibitem{Pani2015}
P.~Pani, L.~Gualtieri, A.~Maselli, and V.~Ferrari,
``Tidal deformations of a spinning compact object,''
\href{https://doi.org/10.1103/PhysRevD.92.024010}{\textit{Phys. Rev. D} \textbf{92} (2015) 024010},
\href{https://arxiv.org/abs/1503.07365}{\texttt{arXiv:1503.07365 [gr-qc]}}.

\bibitem{Hui2021}
L.~Hui, A.~Joyce, R.~Penco, L.~Santoni, and A.~R.~Solomon,
``Static response and Love numbers of Schwarzschild black holes,''
\href{https://doi.org/10.1088/1475-7516/2021/04/052}{\textit{JCAP} \textbf{04} (2021) 052},
\href{https://arxiv.org/abs/2010.00593}{\texttt{arXiv:2010.00593 [hep-th]}}.

\bibitem{Riva2024}
M.~M.~Riva, L.~Santoni, N.~Savi{\'c}, and F.~Vernizzi,
``Vanishing of nonlinear tidal Love numbers of Schwarzschild black holes,''
\href{https://doi.org/10.1016/j.physletb.2024.138710}{\textit{Phys. Lett. B} \textbf{854} (2024) 138710},
\href{https://arxiv.org/abs/2312.05065}{\texttt{arXiv:2312.05065 [gr-qc]}}.

\bibitem{Gurlebeck2015}
N.~G{\"u}rlebeck,
``No-hair theorem for Black Holes in Astrophysical Environments,''
\href{https://doi.org/10.1103/PhysRevLett.114.151102}{\textit{Phys. Rev. Lett.} \textbf{114} (2015) 151102},
\href{https://arxiv.org/abs/1503.03240}{\texttt{arXiv:1503.03240 [gr-qc]}}.

\bibitem{Combaluzier2025}
O.~Combaluzier-Szteinsznaider, L.~Hui, L.~Santoni, A.~R.~Solomon, and S.~S.~C.~Wong,
``Symmetries of vanishing nonlinear Love numbers of Schwarzschild black holes,''
\href{https://doi.org/10.1007/JHEP03(2025)124}{\textit{JHEP} \textbf{03} (2025) 124},
\href{https://arxiv.org/abs/2410.10952}{\texttt{arXiv:2410.10952 [gr-qc]}}.

\bibitem{Bucciotti2026}
B.~Bucciotti,
``Nonzero cubic Love numbers of Schwarzschild black holes,''
\href{https://arxiv.org/abs/2611.25059}{\texttt{arXiv:2611.25059 [hep-th]}}.

\bibitem{LeTiec2021}
A.~Le Tiec, M.~Casals, and E.~Franzin,
``Tidal Love Numbers of Kerr Black Holes,''
\href{https://doi.org/10.1103/PhysRevD.103.084021}{\textit{Phys. Rev. D} \textbf{103} (2021) 084021},
\href{https://arxiv.org/abs/2010.15795}{\texttt{arXiv:2010.15795 [gr-qc]}}.

\bibitem{LeTiecCasals2021}
A.~Le Tiec and M.~Casals,
``Spinning Black Holes Fall in Love,''
\href{https://doi.org/10.1103/PhysRevLett.126.131102}{\textit{Phys. Rev. Lett.} \textbf{126} (2021) 131102},
\href{https://arxiv.org/abs/2007.00214}{\texttt{arXiv:2007.00214 [gr-qc]}}.

\bibitem{Chia2021}
H.~S.~Chia,
``Tidal deformation and dissipation of rotating black holes,''
\href{https://doi.org/10.1103/PhysRevD.104.024013}{\textit{Phys. Rev. D} \textbf{104} (2021) 024013},
\href{https://arxiv.org/abs/2010.07300}{\texttt{arXiv:2010.07300 [gr-qc]}}.

\bibitem{Charalambous2021a}
P.~Charalambous, S.~Dubovsky, and M.~M.~Ivanov,
``On the vanishing of Love numbers for Kerr black holes,''
\href{https://doi.org/10.1007/JHEP05(2021)038}{\textit{JHEP} \textbf{05} (2021) 038},
\href{https://arxiv.org/abs/2102.08917}{\texttt{arXiv:2102.08917 [hep-th]}}.

\bibitem{Chakraborty2026}
S.~Chakraborty, P.~Heidmann, and P.~Pani,
``Fermionic response of black holes in general relativity,''
\href{https://doi.org/10.1103/2yr1-9ymw}{\textit{Phys. Rev. D} \textbf{113} (2026) L061503},
\href{https://arxiv.org/abs/2508.20155}{\texttt{arXiv:2508.20155 [gr-qc]}}.

\bibitem{Gounis2025}
L.-R.~Gounis, A.~Kehagias, and A.~Riotto,
``The vanishing of the non-linear static Love number of Kerr black holes and the role of symmetries,''
\href{https://doi.org/10.1088/1475-7516/2025/03/002}{\textit{JCAP} \textbf{03} (2025) 002},
\href{https://arxiv.org/abs/2412.08249}{\texttt{arXiv:2412.08249 [gr-qc]}}.

\bibitem{Hui2022}
L.~Hui, A.~Joyce, R.~Penco, L.~Santoni, and A.~R.~Solomon,
``Ladder symmetries of black holes: Implications for Love numbers and no-hair theorems,''
\href{https://doi.org/10.1088/1475-7516/2022/01/032}{\textit{JCAP} \textbf{01} (2022) 032},
\href{https://arxiv.org/abs/2105.01069}{\texttt{arXiv:2105.01069 [hep-th]}}.

\bibitem{BenAchour2022}
J.~Ben Achour, E.~R.~Livine, S.~Mukohyama, and J.-P.~Uzan,
``Hidden symmetry of the static response of black holes: applications to Love numbers,''
\href{https://doi.org/10.1007/JHEP07(2022)112}{\textit{JHEP} \textbf{07} (2022) 112},
\href{https://arxiv.org/abs/2202.12828}{\texttt{arXiv:2202.12828 [gr-qc]}}.

\bibitem{BerensEtAl2025}
R.~Berens, L.~Hui, D.~McLoughlin, R.~Penco, and J.~Staunton,
``Geometric Symmetries for the Vanishing of the Black Hole Tidal Love Numbers,''
\href{https://arxiv.org/abs/2510.18952}{\texttt{arXiv:2510.18952 [hep-th]}}.

\bibitem{Charalambous2022}
P.~Charalambous, S.~Dubovsky, and M.~M.~Ivanov,
``Love symmetry,''
\href{https://doi.org/10.1007/JHEP10(2022)175}{\textit{JHEP} \textbf{10} (2022) 175},
\href{https://arxiv.org/abs/2209.02091}{\texttt{arXiv:2209.02091 [hep-th]}}.

\bibitem{Hui2022NZ}
L.~Hui, A.~Joyce, R.~Penco, L.~Santoni, and A.~R.~Solomon,
``Near-Zone Symmetries of Kerr Black Holes,''
\href{https://doi.org/10.1007/JHEP09(2022)049}{\textit{JHEP} \textbf{09} (2022) 049},
\href{https://arxiv.org/abs/2203.08832}{\texttt{arXiv:2203.08832 [hep-th]}}.

\bibitem{Lupsasca2025}
A.~Lupsasca,
``Why there is no Love in black holes,''
\href{https://arxiv.org/abs/2506.05298}{\texttt{arXiv:2506.05298 [gr-qc]}}.

\bibitem{Teukolsky1973}
S.~A.~Teukolsky,
``Perturbations of a rotating black hole. I. Fundamental equations for gravitational, electromagnetic, and neutrino-field perturbations,''
\href{https://doi.org/10.1086/152444}{\textit{Astrophys. J.} \textbf{185} (1973) 635--648}.

\bibitem{MaldacenaStanfordYang2016}
J.~Maldacena, D.~Stanford, and Z.~Yang,
``Conformal symmetry and its breaking in two-dimensional nearly anti-de Sitter space,''
\href{https://doi.org/10.1093/ptep/ptw124}{\textit{PTEP} \textbf{2016} 12C104},
\href{https://arxiv.org/abs/1606.01857}{\texttt{arXiv:1606.01857 [hep-th]}}.

\bibitem{MertensTuriaciVerlinde2017}
T.~G.~Mertens, G.~J.~Turiaci, and H.~L.~Verlinde,
``Solving the Schwarzian via the conformal bootstrap,''
\href{https://doi.org/10.1007/JHEP08(2017)136}{\textit{JHEP} \textbf{08} (2017) 136},
\href{https://arxiv.org/abs/1705.08408}{\texttt{arXiv:1705.08408 [hep-th]}}.

\bibitem{BenAchour2021a}
J.~Ben Achour and E.~R.~Livine,
``Symmetries and conformal bridge in Schwarzschild-(A)dS black hole mechanics,''
\href{https://doi.org/10.1007/JHEP12(2021)152}{\textit{JHEP} \textbf{12} (2021) 152},
\href{https://arxiv.org/abs/2110.01455}{\texttt{arXiv:2110.01455 [gr-qc]}}.

\bibitem{BenAchour2023a}
J.~Ben Achour, E.~R.~Livine, D.~Oriti, and G.~Piani,
``Schr{\"o}dinger Symmetry in Gravitational Mini-Superspaces,''
\href{https://doi.org/10.3390/universe9120503}{\textit{Universe} \textbf{9} (2023) 503},
\href{https://arxiv.org/abs/2207.07312}{\texttt{arXiv:2207.07312 [gr-qc]}}.

\bibitem{BenAchour2023b}
J.~Ben Achour, E.~R.~Livine, and D.~Oriti,
``Schr{\"o}dinger symmetry of Schwarzschild-(A)dS black hole mechanics,''
\href{https://doi.org/10.1103/PhysRevD.108.104028}{\textit{Phys. Rev. D} \textbf{108} (2023) 104028},
\href{https://arxiv.org/abs/2302.07644}{\texttt{arXiv:2302.07644 [gr-qc]}}.

\bibitem{BenAchour2019}
J.~Ben Achour and E.~R.~Livine,
``Cosmology as a CFT$_1$,''
\href{https://doi.org/10.1007/JHEP12(2019)031}{\textit{JHEP} \textbf{12} (2019) 031},
\href{https://arxiv.org/abs/1909.13390}{\texttt{arXiv:1909.13390 [gr-qc]}}.

\bibitem{BenAchour2020}
J.~Ben Achour and E.~R.~Livine,
``Conformal structure of FLRW cosmology: spinorial representation and the $\mathfrak{so}(2,3)$ algebra of observables,''
\href{https://doi.org/10.1007/JHEP03(2020)067}{\textit{JHEP} \textbf{03} (2020) 067},
\href{https://arxiv.org/abs/2001.11807}{\texttt{arXiv:2001.11807 [gr-qc]}}.

\bibitem{BenAchour2021b}
J.~Ben Achour,
``Proper time reparametrization in cosmology: M{\"o}bius symmetry and Kodama charges,''
\href{https://doi.org/10.1088/1475-7516/2021/12/005}{\textit{JCAP} \textbf{12} (2021) 005},
\href{https://arxiv.org/abs/2103.10700}{\texttt{arXiv:2103.10700 [gr-qc]}}.

\bibitem{Shoom2015}
A.~A.~Shoom,
``Distorted stationary rotating black holes,''
\href{https://doi.org/10.1103/PhysRevD.91.064030}{\textit{Phys. Rev. D} \textbf{91} (2015) 064030},
\href{https://arxiv.org/abs/1501.06579}{\texttt{arXiv:1501.06579 [gr-qc]}}.

\bibitem{Pereniguez2026}
D.~Pere{\~n}iguez and E.~Karnickis,
``Nonzero Love numbers of magnetic black holes,''
\href{https://doi.org/10.1103/m8wj-gxss}{\textit{Phys. Rev. D} \textbf{113} (2026) L081502},
\href{https://arxiv.org/abs/2509.12418}{\texttt{arXiv:2509.12418 [gr-qc]}}.

\bibitem{Chakraborty2026KN}
S.~Chakraborty, T.~Katagiri, P.~Pani, and J.-X.~Shi,
``Vanishing Love numbers of Kerr-Newman black holes,''
\href{https://arxiv.org/abs/2610.17179}{\texttt{arXiv:2610.17179 [gr-qc]}}.

\bibitem{Zhang2026}
A.~Zhang,
``Horizon Resonances Give Black Holes Cubic Love Numbers,''
\href{https://arxiv.org/abs/2612.01349}{\texttt{arXiv:2612.01349 [gr-qc]}}.

\end{thebibliography}
\end{document}